\documentclass[lettersize,journal]{IEEEtran}
\usepackage{amsmath,amsfonts,amssymb,amsthm}
\usepackage{algorithmic}
\usepackage{algorithm}
\usepackage{array}
\usepackage{textcomp}
\usepackage{stfloats}
\usepackage{url}
\usepackage{verbatim}
\usepackage{graphicx}
\usepackage{cite}
\usepackage{booktabs}
\usepackage{xcolor}
\usepackage{listings}
\usepackage{eso-pic}
\newcommand{\F}{\mathbb{F}_2}
\newcommand{\rk}{\operatorname{R}}
\newcommand{\supp}{\operatorname{supp}}
\newtheorem{proposition}{Proposition}
\newtheorem{theorem}{Theorem}
\begin{document}
\AddToShipoutPictureFG*{\setlength{\unitlength}{1bp}\put(306,14){\makebox(0,0)[b]{\fontsize{7.5}{9}\selectfont\shortstack{This work has been submitted to the IEEE for possible publication. Copyright may be transferred without notice,\\after which this version may no longer be accessible. Preprint posted 20 December 2026.}}}}

\title{Fewer Multiplications for Truncated Binary Polynomial Products:
New Bilinear Upper Bounds with Lean Certificates}

\author{Pallav~Pokhriyal%
\thanks{P. Pokhriyal is with Kfintech (e-mail: pallav01@gmail.com; ORCID: 0009-0001-5356-7663).}}

\markboth{IEEE Transactions on Computers}{Pokhriyal: Truncated Binary Polynomial Products}

\maketitle

\begin{abstract}
The truncated product $c = ab \bmod x^n$ of two binary polynomials of degree less than $n$ is a basic
primitive of polynomial arithmetic. Its bilinear complexity over $\F$, the least number of
multiplications in a bilinear algorithm, is known exactly only for small $n$. We first correct the
baseline. Two published results combine to give 35, 39 and 44 multiplications for $n=11$, $12$ and $13$, one fewer than the values
listed in recent tables, and interpolation on algebraic curves, also published, lowers the bound for $n=13$ to 43 and for several larger sizes.
We then go below this baseline. A search restricted to symmetric algorithms gives 38 for $n=12$. It also reaches 25, 30 and 34 for $n=9$, $10$ and
$11$, values that other authors posted in December 2026. For larger $n$ we insert into the interpolation a small bilinear map
that computes the lowest coefficients and the cross term of a split product together, an idea recently used over $\mathbb{F}_3$. We
find versions of this map with 16, 20 and 28 multiplications, where the old rule needs 17 and 22 and its extension to five terms 31, and the combination improves the
baseline for $n=14$, $15$, $18$ and every $n$ from 21 to 30. Each of our 22 algorithms is checked by two separately written programs and by a Lean~4
certificate, which proves the identity in every ring of characteristic~2, commutative or not.
\end{abstract}

\begin{IEEEkeywords}
Polynomial multiplication, bilinear complexity, tensor rank, short product, GF(2),
Reed--Muller codes, formal verification, Lean
\end{IEEEkeywords}

\section{Introduction}\label{sec:intro}

\IEEEPARstart{M}{ultiplying} polynomials with fewer coefficient multiplications is one of the oldest
questions in computer arithmetic, going back to Karatsuba~\cite{karatsuba1962}. Over
$\F$ a coefficient multiplication is an AND gate and an addition is an XOR. Small
optimal or near-optimal formulae serve as base cases of recursive multipliers and
are studied for their own sake~\cite{montgomery2005karatsuba,cenk2009crt,barbulescu2012optimal}.

We study the \emph{truncated} (``short'' or ``low'') product
\begin{equation}
c_k=\sum_{i+j=k} a_i b_j,\qquad 0\le k<n, \label{eq:trunc}
\end{equation}
that is, $c = ab \bmod x^n$ for $a,b$ of degree less than $n$. The schoolbook method uses $n(n+1)/2$
multiplications. We write $\rk(T_n)$ for the bilinear complexity over $\F$, the rank of the associated
tensor $T_n$. Cenk and \"Ozbudak~\cite{cenk2011modxn} gave upper bounds in 2011, and
Wang~\cite{wang2026lower} recently proved lower bounds by an automated method and, as a side result, found
a 26-term algorithm for $n=9$.

\paragraph*{Contributions}
\begin{itemize}
\item \emph{A corrected baseline.} Proposition~4.3 of~\cite{cenk2011modxn}, combined with published full-product
formulas~\cite{montgomery2005karatsuba,cenk2009crt,cenk2011modxn}, gives 35, 39, 44 and 48 for $n=11,\dots,14$, which we built and checked, and 53 and 57 for $n=15$ and $16$ where its side condition holds
(Section~\ref{sec:base}); recent tables list one more for each of these sizes. Interpolation on curves of higher
genus~\cite{chudnovsky1988,randriambololona2012} lowers several of these values further (Section~\ref{sec:boundary}).
\item \emph{A new small algorithm} (Table~\ref{tab:results}): 38 multiplications for $n=12$. The search also reaches 25, 30 and 34 for
$n=9,10,11$, values posted by others in December 2026; Section~\ref{sec:conc} gives the dates and credits 34 to them.
\item \emph{A construction for larger $n$} (Section~\ref{sec:boundary}) that improves the baseline for $n=14$, $15$, $18$ and
for all $21\le n\le30$, by one or two multiplications. It combines interpolation on curves of genus one and three with small boundary maps
that cost 16, 20 and 28 multiplications instead of 17, 22 and 31; the last two are listed in full.
\item \emph{A fast search} (Section~\ref{sec:search}). Symmetric algorithms form a coset of a Reed--Muller code, so a complete set of moves
between them is known. Annealing over these moves at a fixed low temperature reaches 34 for $n=11$ in seconds on one core.
\item \emph{Machine-checked proofs.} A Lean~4~\cite{demoura2021lean4} certificate over Mathlib~\cite{mathlib2020} of the multiplication identity of each of our 22 algorithms, $9\le n\le30$.
\end{itemize}

\section{Background and baseline}\label{sec:bg}

A bilinear algorithm of rank $r$ for~\eqref{eq:trunc} is a set of coefficients
$\alpha_{t,i},\beta_{t,j},\gamma_{t,k}\in\F$ such that
\begin{equation}
c_k=\sum_{t=1}^{r}\gamma_{t,k}\,P_t,\qquad
P_t=\Big(\sum_i\alpha_{t,i}a_i\Big)\Big(\sum_j\beta_{t,j}b_j\Big). \label{eq:bilinear}
\end{equation}
Each $P_t$ costs one multiplication; everything else is additions. The least such $r$ is $\rk(T_n)$,
the rank of the tensor with $T_n[i,j,k]=1$ iff $i+j=k<n$~\cite{burgisser1997act}. The identity holds over $\F$
exactly when, for every $(i,j,k)$, the number of $t$ with $\alpha_{t,i}=\beta_{t,j}=\gamma_{t,k}=1$ is odd if
$i+j=k$ and even otherwise.

\paragraph*{A small example} For $n=3$ the schoolbook method uses six products. Five suffice:
\begin{gather*}
P_1=a_0b_0,\; P_2=a_1b_1,\; P_3=(a_0+a_1)(b_0+b_1),\\
P_4=a_2b_2,\; P_5=(a_0+a_2)(b_0+b_2),
\end{gather*}
with $c_0=P_1$, $c_1=P_1+P_2+P_3$ and $c_2=P_1+P_2+P_4+P_5$. Here $\alpha_t=\beta_t$ in every product. We call such
an algorithm \emph{symmetric}.

\subsection{What the published formulas give}\label{sec:base}

Let $P_m$ be the full product of two $m$-term polynomials. The best published bounds over $\F$ that we know of are
$\rk(P_m)\le 17,22,26,30,35,39,44,48,53,57$ for $m=6,\dots,15$
\cite{montgomery2005karatsuba,cenk2009crt},~\cite[Table~1]{cenk2011modxn}. Those for $m\ge8$ come from the Chinese
remainder theorem: the product is recovered from its residues modulo $x^{e}$, $(x+1)^{e}$ and irreducible polynomials,
and from its top coefficients (the place at infinity). Two published rules turn them into bounds for $T_n$. Split
$n=m+k$ with $k\le m$. Then
\begin{align}
\rk(T_n)&\le\rk(P_m)+2\rk(T_k), \label{eq:rule1}\\
\rk(T_n)&\le\rk(P_m)+\tfrac{k(k+3)}{2}. \label{eq:rule2}
\end{align}
Rule~\eqref{eq:rule1} is~\cite[Thm.~3.1]{cenk2011modxn}, the splitting behind Mulders' short
product~\cite{mulders2000short}. Rule~\eqref{eq:rule2} is~\cite[Prop.~4.3]{cenk2011modxn}, stated there
for $k=2,3,4$ and for formulas that use the products $a_ib_i$, $i<k$. It computes $a_ib_{m+j}+a_{m+j}b_i$, for $i+j<k$, as
$(a_i+a_{m+j})(b_i+b_{m+j})-a_ib_i-a_{m+j}b_{m+j}$. The increments are $5$, $9$ and $14$, against $6$, $10$ and $16$
in~\eqref{eq:rule1}.

Cenk and \"Ozbudak applied~\eqref{eq:rule2} to formulas that hold over every ring. Over $\F$ their own full-product
formulas are shorter, and
\[
\begin{aligned}
\rk(T_{11})&\le 26+9=35,\quad& \rk(T_{12})&\le 30+9=39,\\
\rk(T_{13})&\le 39+5=44,& \rk(T_{14})&\le 39+9=48.
\end{aligned}
\]
We have not found these values stated anywhere. Wang~\cite[Table~6]{wang2026lower} lists 36 for $n=11$, and Koyfman
\cite[Table~7]{koyfman2026} lists 36, 40, 45, 49, 54 and 58 for $n=11,\dots,16$, those for $n\ge12$ from rule~\eqref{eq:rule1}. We built the
algorithms for 35, 39, 44 and 48 ($n=11,\dots,14$) explicitly and checked them like our own; for $n=15$ and $16$ we did not check the side condition.

Column ``$\mathbb{P}^1$'' of Table~\ref{tab:results} is the least value obtained from~\eqref{eq:rule1} and~\eqref{eq:rule2} over all $k$,
together with the tabulated bounds for $T_n$ (26 for $n=9$~\cite{wang2026lower}, also $17+9$). To make this bar as low as we could, we
used~\eqref{eq:rule2} for every $k$, also when the formula for $A_0B_0$ lacks the products $a_ib_i$, and optimised the Chinese-remainder formulas ourselves, with irreducible
factors of degree up to six. Column ``curves'' is a lower bar still, from interpolation on curves of higher genus; Section~\ref{sec:boundary}
explains it. Our claims of improvement are against this column.

\subsection{Other recent work}\label{sec:conc}

Two public posts of December 2026 treat the same products over $\F$. A preprint with code~\cite{scientist42} (3~December) gives
25, 30, 34, 42, 50 and 57 for $n=9,\dots,14$. An issue thread~\cite{slime2026} (from 2~December) gives 30 for $n=10$, 35 and then 34
for $n=11$, 41 for $n=12$ and 25 for $n=9$. We checked the algorithms for $n\le12$, and they are valid.

Our own first results came from walks on the flip graph~\cite{kauers2022flip,arai2024adaptive}, which Chen and
Kauers~\cite{chen2025flippoly} had applied to full products. They gave 25, 30, 35 and 39 for $n=9,\dots,12$, and
hashes of these algorithms were timestamped on 2~December, before either post. We learned of the posts on 10~December and
developed the search of Section~\ref{sec:search} after that. It starts from the schoolbook algorithm and uses no posted
algorithm, but the algorithms in~\cite{slime2026} are symmetric, which encouraged us to search only symmetric ones. So the bound of
34 for $n=11$ is due to these posts; 25 and 30 were found more than once; 38 for $n=12$ and the bounds below the ``curves'' column
for $n\ge14$ are new as far as we know. We posted the algorithms for $n=12$ and $13$ in the same thread on 10~December. When we posted
43 for $n=13$ we compared it only with column ``$\mathbb{P}^1$''; Section~\ref{sec:boundary} shows that 43 also follows from published methods. On 11~December we posted there a correction for $n=13$ and our values for $14\le n\le30$, with hashes of the algorithm files but not the algorithms.

The boundary map of Section~\ref{sec:boundary} follows Pullagurla~\cite{pullagurla2026}, who used it over $\mathbb{F}_3$
(27~November 2026) with the Chinese remainder theorem, and gives no values over $\F$. We combine it with interpolation on curves.

\begin{table}[t]
\caption{Upper bounds on $\rk(T_n)$. $\mathbb{P}^1$: the best we can derive from published formulas (Section~\ref{sec:base}). Curves: the same, with interpolation on curves of genus at most four (Section~\ref{sec:boundary}). Posts: the lower of~\cite{scientist42,slime2026}. Bold: below the curves column. Our entries for $n\le12$ come from the search of Section~\ref{sec:search}, the others from Theorem~\ref{thm:boundary}.}
\label{tab:results}
\centering
\setlength{\tabcolsep}{4pt}
\begin{tabular}{@{}rcccc@{\qquad}rccc@{}}
\toprule
$n$ & $\mathbb{P}^1$ & curves & posts & ours & $n$ & $\mathbb{P}^1$ & curves & ours\\
\midrule
9 & 26 & 26 & 25 & \textbf{25} & 20 & 77 & 75 & 75\\
10 & 31 & 31 & 30 & \textbf{30} & 21 & 81 & 81 & \textbf{80}\\
11 & 35 & 35 & 34 & \textbf{34} & 22 & 86 & 85 & \textbf{84}\\
12 & 39 & 39 & 41 & \textbf{38} & 23 & 92 & 90 & \textbf{89}\\
13 & 44 & 43 & 50 & 43 & 24 & 96 & 95 & \textbf{94}\\
14 & 48 & 48 & 57 & \textbf{47} & 25 & 101 & 100 & \textbf{99}\\
15 & 53 & 52 & -- & \textbf{51} & 26 & 107 & 105 & \textbf{104}\\
16 & 57 & 57 & -- & 57 & 27 & 111 & 110 & \textbf{108}\\
17 & 62 & 61 & -- & 61 & 28 & 116 & 115 & \textbf{114}\\
18 & 66 & 66 & -- & \textbf{65} & 29 & 122 & 120 & \textbf{119}\\
19 & 71 & 70 & -- & 70 & 30 & 126 & 125 & \textbf{123}\\
\bottomrule
\end{tabular}
\end{table}

\section{Symmetric algorithms}\label{sec:sym}

For $\ell\in\F^n$ write $\ell\cdot a=\sum_i\ell_ia_i$. A symmetric algorithm is a function $g$ from the nonzero vectors
$\ell\in\F^n$ to the polynomials of degree less than $n$ over $\F$, with
\begin{equation}
\sum_{k<n}c_kx^k=\sum_{\ell\ne0}(\ell\cdot a)(\ell\cdot b)\,g(\ell). \label{eq:sym}
\end{equation}
Its rank is $|\supp g|$, the number of $\ell$ with $g(\ell)\ne0$. Comparing coefficients of $a_ib_j$, \eqref{eq:sym} holds iff
\begin{equation}
\sum_{\ell\ne0}\ell_i\ell_j\,g(\ell)=[\,i+j<n\,]\,x^{i+j}\qquad(0\le i\le j<n). \label{eq:symcond}
\end{equation}
Symmetric algorithms exist for every $n$, since $a_ib_j+a_jb_i=(a_i+a_j)(b_i+b_j)+a_ib_i+a_jb_j$. Each one gives an upper bound on
$\rk(T_n)$; algorithms that are not symmetric might do better.

Seroussi and Lempel~\cite{seroussi1984} characterised symmetric algorithms over a finite field as cosets of a linear code and showed that
finding an optimal one is a decoding problem. Over $\F$ the code is a Reed--Muller code, which gives a complete set of local moves.

\begin{proposition}\label{prop:moves}
Let $n\ge3$, let $w$ be a polynomial of degree less than $n$, and let $F\subset\F^n$ be a three-dimensional affine subspace. Adding $w$ to $g(\ell)$ for every nonzero
$\ell\in F$ turns a symmetric algorithm for $T_n$ into another one. Any two symmetric algorithms for $T_n$ are connected by such moves.
\end{proposition}
\begin{proof}
Two algorithms differ by a function $h$ with $\sum_\ell\ell_i\ell_jh(\ell)=0$ for all $i\le j$. Take one coordinate of $h$. Since $\ell_i^2=\ell_i$, it
is orthogonal to all monomials of degree one and two. The value $h(0)$ is free, and we choose it so that $\sum_\ell h(\ell)=0$. Then $h$ is
orthogonal to all polynomials of degree at most two, i.e.\ to the code $RM(2,n)$, so it lies in the dual code $RM(n-3,n)$. That code is
spanned by the indicator functions of the three-dimensional affine subspaces~\cite[Ch.~13]{macwilliams1977}. Conversely, each indicator is in the dual code.
\end{proof}

If $F$ contains $0$, the move changes seven values of $g$, otherwise eight. The rank falls when more of these values equal $w$ than
equal $0$.

\paragraph*{Fixing the top products} Let $n=m+K$ with $1\le K\le m$, and let $e_i$ be the $i$th unit vector. Rule~\eqref{eq:rule2} uses the
products with $\ell=e_{m+j}$ and $\ell=e_i+e_{m+j}$, $i+j<K$. More generally, choose any $L_0,\dots,L_{K-1}\in\F^m$ and use
\begin{equation}
p_j=e_{m+j}+L_j\ \ (j<K),\qquad e_i+p_j\ \ (i+j<K), \label{eq:ext}
\end{equation}
with $g(e_i+p_j)=x^{m+i+j}$ and $g(p_j)=\sum_{i<K-j}x^{m+i+j}$. These are $K(K+3)/2$ products.

\begin{proposition}\label{prop:core}
The products~\eqref{eq:ext} complete a function $g'$ on the nonzero vectors of $\F^m$ to a symmetric algorithm for $T_n$ iff $g'$ computes the product of two
$m$-term polynomials modulo $x^n$, plus
\[
\sum_{i+j<K}x^{m+i+j}\bigl(a_ib_i+a_i(L_j\cdot b)+(L_j\cdot a)b_i\bigr).
\]
\end{proposition}
\begin{proof}
The products for $e_i+p_j$ and $p_j$ sum to $a_i(p_j\cdot b)+(p_j\cdot a)b_i+a_ib_i$. The part that involves the top variables is
$a_ib_{m+j}+a_{m+j}b_i$, with output $x^{m+i+j}$. Over all $i+j<K$ these are exactly the terms of $T_n$ with a top variable, because $2m\ge n$. The rest is
the stated sum.
\end{proof}

We call $g'$ a \emph{core} of depth $K$. It gives rank $|\supp g'|+K(K+3)/2$. The vectors $L_j$ are free: replacing $L_j$ by
$L_j+y$ changes $g'$ by $x^{m+i+j}$ on the three points $e_i,y,e_i+y$, for each $i<K-j$ (if $y\notin\{0,e_i\}$; otherwise $g'$ is unchanged). For $K=1$ these are two products, both with output $x^{n-1}$.

Searches without fixed structure find this symmetry by themselves. The map $a\mapsto(1+x^{n-1})a$, applied to $a$ and $b$, is a symmetry of $T_n$ (it fixes $c$, as $(1+x^{n-1})^2\equiv1\pmod{x^n}$), and an algorithm of the form~\eqref{eq:ext} with
$K=1$ is invariant under it: the map swaps the two top products, which both have output $x^{n-1}$, and fixes every other product. We ran the search of Section~\ref{sec:search} without any fixed structure ($K=0$) from many seeds and counted how often the result has this symmetry: 1500 of 1500 for $n=9$; 599 of 600 for $n=10$; 300 of 300 for $n=11$; 4 of 4 for $n=12$; 7 of 7 for $n=13$ (at the ranks of Table~\ref{tab:results}).

\section{Search}\label{sec:search}

A state is a core $g'$ of depth $K$ with its vectors $L_j$. We anneal on $E=|\supp g'|$ with two kinds of moves.
\begin{itemize}
\item \emph{Flat move} (probability 7/8). Pick three points of the support. With probability 1/2 take the seven nonzero points of their span; otherwise
pick a fourth support point and take the affine subspace through all four. Add $w$ on it, where $w$ is the value of $g'$ at a random one of the first three points.
\item \emph{Free move} (1/8). Replace $L_j$ by $L_j+y$, with $y$ or $y+e_i$ in the support.
\end{itemize}
A move that changes $E$ by $\Delta$ is accepted if $\Delta\le0$, and with probability $e^{-\Delta/\tau}$ otherwise, as long as $E$ stays within 12 of the best value seen.
The start is the schoolbook algorithm in the symmetric form of Section~\ref{sec:sym}. Every time the best rank falls, the program rebuilds the full
algorithm for $T_n$ and checks it against~\eqref{eq:trunc} before writing it. The random generator is seeded, so a run that stops at its target
rank is reproducible. The program is about 80 lines of C and makes 30 to 60 million moves per second on one core (Intel Core Ultra~9 285HX, 24 cores).

\begin{table}[t]
\caption{Reaching rank 34 for $n=11$: successful runs out of ten within 200~s on one core, and the median number of moves of the successful runs. Left: depth $K=1$, varying temperature
$\tau$; ``cooled'' falls geometrically from 0.7 to 0.1 every $2\times10^9$ moves. Right: $\tau=0.12$, varying $K$ ($K=0$: no fixed structure).}
\label{tab:temp}
\centering
\setlength{\tabcolsep}{4.2pt}
\begin{tabular}{@{}lcc@{\qquad}lcc@{}}
\toprule
$\tau$ & runs & moves & $K$ & runs & moves\\
\midrule
0.08 & 8/10 & $1.9\cdot10^{9}$ & 0 & 10/10 & $3.7\cdot10^{8}$\\
0.10 & 10/10 & $1.9\cdot10^{8}$ & 1 & 10/10 & $2.3\cdot10^{8}$\\
0.12 & 10/10 & $2.3\cdot10^{8}$ & 2 & 10/10 & $3.5\cdot10^{8}$\\
0.14 & 10/10 & $1.3\cdot10^{9}$ & 3 & 10/10 & $1.8\cdot10^{8}$\\
0.16 & 0/10 & -- & 4 & 0/10 & --\\
0.18 & 0/10 & -- &  &  & \\
cooled & 9/10 & $1.9\cdot10^{9}$ &  &  & \\
\bottomrule
\end{tabular}
\end{table}

\paragraph*{Temperature and depth} Temperature matters most (Table~\ref{tab:temp}, left). At $\tau=0.10$ and $0.12$ every run reaches 34, with medians of $1.9\cdot10^{8}$ and $2.3\cdot10^{8}$ moves, or 5 and 7~s. At $\tau=0.08$ and $0.14$ the median is 5 to 10 times larger, and at $0.16$ and $0.18$ no run succeeds. Cooling from $0.7$ works in nine of ten runs but takes about 8 times as many moves as $\tau=0.12$: three quarters of that schedule lie above $0.16$. The depth matters less. With $K=0,1,2,3$ every run succeeds, and ten runs each are too few to rank these values; with $K=4$ none does.

\begin{table}[t]
\caption{Search at fixed temperature from the schoolbook start: successful runs within the cap, on one core each, and moves until success.}
\label{tab:runs}
\centering
\setlength{\tabcolsep}{4pt}
\begin{tabular}{@{}cccccccc@{}}
\toprule
$n$ & rank & $K$ & $\tau$ & cap & runs & median & range\\
\midrule
9 & 25 & 1 & 0.11 & 120\,s & 10/10 & $1.6\cdot10^{6}$ & $2.2\cdot10^{5}$--$4.5\cdot10^{6}$\\
10 & 30 & 1 & 0.11 & 120\,s & 10/10 & $1.1\cdot10^{6}$ & $(0.5$--$9.5)\cdot10^{6}$\\
11 & 34 & 1 & 0.12 & 200\,s & 10/10 & $2.3\cdot10^{8}$ & $5.7\cdot10^{7}$--$1.6\cdot10^{9}$\\
12 & 38 & 0 & 0.12 & 900\,s & 4/16 & $1.9\cdot10^{10}$ & $(0.7$--$3.4)\cdot10^{10}$\\
12 & 38 & 1 & 0.12 & 900\,s & 5/16 & $3.2\cdot10^{10}$ & $(0.5$--$4.0)\cdot10^{10}$\\
12 & 38 & 2 & 0.12 & 900\,s & 0/16 & -- & --\\
13 & 43 & 0 & 0.11 & 900\,s & 7/16 & $1.1\cdot10^{10}$ & $(0.3$--$5.1)\cdot10^{10}$\\
13 & 43 & 1 & 0.11 & 900\,s & 9/16 & $1.6\cdot10^{10}$ & $(0.4$--$4.0)\cdot10^{10}$\\
13 & 43 & 2 & 0.11 & 900\,s & 6/16 & $2.8\cdot10^{10}$ & $(1.5$--$5.1)\cdot10^{10}$\\
\bottomrule
\end{tabular}
\end{table}

\paragraph*{Results of the search} Table~\ref{tab:runs} lists the runs for the other sizes. Ranks 25 and 30 for $n=9$ and $10$ take about a million moves, a small fraction of a second. Rank 43 for $n=13$ was reached in 22 of 48 runs, the others stopping at 44, and 38 for $n=12$ in only 9 of 48, the others stopping at 39. We know of no reason why $n=12$ is harder. For $n=14$ the program found nothing below 48.

\paragraph*{Comparison with flip graphs} Our earlier walker uses flips, reductions and plus transitions~\cite{kauers2022flip,arai2024adaptive} on unrestricted algorithms. From the schoolbook start it reached
30 for $n=10$ in 134~s, 35 for $n=11$ in 23~s and nothing lower in 6~h, 40 for $n=12$ after 4.3~h, and 45 and 54 for $n=13$ and $14$ in 24~h each. It needed a published 26-term start to
reach 25 for $n=9$, and restarts from a pool of 40-term algorithms to reach 39 for $n=12$. The two programs differ in more than one respect, so this does not isolate the effect of symmetry.

\paragraph*{What the 38 is made of} The formula with 39 products for $n=12$ takes $m=9$, $k=3$ and the residues of the nine-term product modulo $x^2+x+1$ and the two irreducible cubics, for $3+6+6=15$ products. The residues
modulo $x^3$ and $(x+1)^3$, the top three coefficients and rule~\eqref{eq:rule2} cost $5+5+5+9=24$, each truncated part costing $\rk(T_3)=5$. With the 15 products of the first group held fixed, the search still reaches 38 for $n=12$, and 34 for
$n=11$. So at $n=12$ the saving is in the second group, where 23 products can replace 24. We have no algebraic explanation.

\section{Boundary maps}\label{sec:boundary}

Split $a=A_0+x^mA_1$ and $b=B_0+x^mB_1$ with $n=m+k$, $k\le m$. Then
\begin{equation}
ab\equiv A_0B_0+x^m\,(A_0B_1+A_1B_0 \bmod x^k)\pmod{x^n}. \label{eq:split}
\end{equation}
Both rules of Section~\ref{sec:base} compute $A_0B_0$ first and the cross term afterwards. Pullagurla~\cite{pullagurla2026} instead computes the cross term together with the residue of $A_0B_0$ modulo
a small power of $x$. Let $J_{s,k}$ be the bilinear map
\[
J_{s,k}:\quad (A_0B_0\bmod x^{s},\ A_0B_1+A_1B_0\bmod x^k),
\]
which depends only on the lowest $\max(s,k)$ coefficients of $A_0,B_0$ and on the $k$ coefficients of $A_1,B_1$, and let $\rho(s,k)$ be its rank.

The Chinese remainder theorem used in Section~\ref{sec:base} is interpolation on the projective line $\mathbb{P}^1$, which over $\F$
has only three rational points, one place of degree two and two of degree three. Chudnovsky and Chudnovsky~\cite{chudnovsky1988} interpolate
on curves of higher genus, which can have more places of small degree, and Randriambololona~\cite[Thm.~3.5]{randriambololona2012} states the
method for the algebra $\mathbb{F}_q[t]/(t^n)$, the local ring of a rational point to order $n$. The boundary map fits into it unchanged.
Write $\mu(d,u)$ for the rank over $\F$ of multiplication in $\mathbb{F}_{2^d}[t]/(t^u)$; thus $\mu(1,u)=\rk(T_u)$, and $\mu(d,1)\le3,6,9,13,15$ for $d=2,\dots,6$.

\begin{theorem}[after~\cite{pullagurla2026,randriambololona2012}]\label{thm:boundary}
Let $X$ be a smooth projective geometrically irreducible curve of genus $g$ over $\F$, $Q$ a rational point of $X$, and $G=\sum_iu_iP_i$ with distinct places
$P_i\ne Q$ of degree $d_i$ and $u_i\ge1$. Let $s,k\ge1$ and $n=m+k$ with $\max(s,k)\le m$. If there is a divisor $D$ of degree $m+g-1$ such that $D-mQ$ is non-special
and $\ell(2D-sQ-G)=0$, then
\[
\rk(T_n)\le\rho(s,k)+\sum_i\mu(d_i,u_i).
\]
\end{theorem}
\begin{proof}
Replacing $D$ by a linearly equivalent divisor changes none of the conditions, so we may assume that $Q$ and the $P_i$ are not in the support of $D$.
Let $t$ be a uniformizer at $Q$, and identify $x$ with $t$. As $D-mQ$ is non-special of degree $g-1$, Riemann--Roch gives $\ell(D-mQ)=0$, and $\ell(D)=m$ since $i(D)\le i(D-mQ)=0$. So expansion at $Q$ maps the Riemann--Roch space
$L(D)$ bijectively onto the polynomials of degree less than $m$ in $t$. Let $f_a\in L(D)$ be the preimage of $A_0$, with expansion
$A_0+t^m\varphi(A_0)+\cdots$, $\varphi$ linear, and $f_b$ that of $B_0$. With $A_1'=A_1-\varphi(A_0)\bmod t^k$ and $B_1'=B_1-\varphi(B_0)\bmod t^k$,
which are linear in $a$ and $b$, we get $ab\equiv f_af_b+t^m(A_0B_1'+A_1'B_0)\pmod{t^n}$, as $2m\ge n$. The function $f_af_b\in L(2D)$ is determined by its residues at the $P_i$
to order $u_i$ and by its expansion at $Q$ modulo $t^s$, because $\ell(2D-sQ-G)=0$. As $\F$ is perfect, the residue ring of $P_i$ to order $u_i$ is $\mathbb{F}_{2^{d_i}}[t]/(t^{u_i})$,
so the residues cost $\mu(d_i,u_i)$ products. The expansion at $Q$ is $A_0B_0\bmod t^s$, since $s\le m$, and
$J_{s,k}$, applied to $(A_0,A_1')$ and $(B_0,B_1')$, gives it together with the cross term. Everything else is linear.
\end{proof}

On $\mathbb{P}^1$, with $Q$ at $x=0$, the conditions hold whenever $s+\deg G\ge2m-1$, and the theorem becomes the $\F$ form of the construction of~\cite{pullagurla2026}
with the residues modulo $(x+1)^e$, the top coefficients and the irreducible factors. In general $\ell(2D-sQ-G)=0$ needs $\deg(2D-sQ-G)\le g-1$, that is $s+\deg G\ge2m+g-1$, so each unit of
genus costs one more degree but may bring cheaper places. We do not check the conditions in general. We build each algorithm instead:
we compute a basis of $L(D)$ from forms on a plane model of $X$, expand it at every place used, collect the products and solve for the outputs,
and the result passes the checks of Section~\ref{sec:verif}. Our bounds therefore rest on these checks, not on the conditions, which we do not verify separately.

Computing $A_0B_0\bmod x^s$ first and then applying~\eqref{eq:rule2} gives $\rho(s,k)\le\rk(T_s)+k(k+3)/2$ for $s\ge k$, under the side condition of that rule.
With this value of $\rho$, Theorem~\ref{thm:boundary} uses only published ingredients. Column ``curves'' of Table~\ref{tab:results} is the least value it gives,
with three concessions that make the bar lower: we used $\rk(T_s)+k(k+3)/2$ for every $s$ and $k$, also for $s<k$ and for $k=5$, where~\cite{cenk2011modxn} does not give it; we ignored the existence of $D$; and we used every place type
in~\cite[Tables~2--3]{ballet2021}, namely $\mu(d,1)\le22,24$ for $d=7,8$ and $\mu(2,2)\le9$, $\mu(2,3)\le15$, $\mu(2,4)\le21$, $\mu(3,2)\le16$, $\mu(4,2)\le24$.
Each concession can only lower the bar, so the column is at most what these published constructions give on curves of genus at most four, and a value below it is below all of them.
We took the minimum over every isogeny class of curves of genus at most four over $\F$ with a rational point, 710 in all, found by enumerating hyperelliptic curves,
plane cubics and quartics and curves of genus four on quadrics in $\mathbb{P}^3$, and computing their numbers of places. Genus four never gave a lower value
than genus at most three. For genus five and six we did not enumerate curves but took every possible zeta function: every real Weil polynomial, with all roots in $[-2\sqrt2,2\sqrt2]$, whose numbers of places of degree one to eight are nonnegative, 8{,}265 and 95{,}762 of them. This set contains every curve of these genera, and at every size where we claim an improvement the bar it gives is above our value (Table~\ref{tab:g56}). For $24\le n\le30$ these bars for genus five and six equal column ``curves''. We have not excluded curves of higher genus, which need a still higher degree. Already this bar is 43 for $n=13$, one below column ``$\mathbb{P}^1$'', on the elliptic curve with three rational points.

\begin{table}[t]
\caption{The bar at every size where we claim an improvement. Curves: column ``curves'' of Table~\ref{tab:results}, genus at most four. $g=5,6$: the least value of the same bound over all real Weil polynomials of genus five and six with nonnegative numbers of places of degree one to eight, a set that contains every curve of these genera.}
\label{tab:g56}
\centering
\setlength{\tabcolsep}{3.6pt}
\begin{tabular}{@{}rcccc@{\qquad}rcccc@{}}
\toprule
$n$ & curves & $g{=}5$ & $g{=}6$ & ours & $n$ & curves & $g{=}5$ & $g{=}6$ & ours\\
\midrule
12 & 39 & 42 & 43 & 38 & 24 & 95 & 95 & 95 & 94\\
14 & 48 & 50 & 51 & 47 & 25 & 100 & 100 & 100 & 99\\
15 & 52 & 54 & 55 & 51 & 26 & 105 & 105 & 105 & 104\\
18 & 66 & 67 & 68 & 65 & 27 & 110 & 110 & 110 & 108\\
21 & 81 & 81 & 81 & 80 & 28 & 115 & 115 & 115 & 114\\
22 & 85 & 85 & 86 & 84 & 29 & 120 & 120 & 120 & 119\\
23 & 90 & 90 & 91 & 89 & 30 & 125 & 125 & 125 & 123\\
\bottomrule
\end{tabular}
\end{table}

\begin{table}[t]
\caption{Multiplications for $J_{s,k}$ over $\F$: the best we found and, in parentheses when larger, $\rk(T_s)+k(k+3)/2$ with the bounds $1,3,5,8,11,14,18$ for $\rk(T_s)$, a bound on $\rho(s,k)$ only for $s\ge k$. No value is claimed to be optimal; --: not searched.}
\label{tab:rho}
\centering
\setlength{\tabcolsep}{4.5pt}
\begin{tabular}{@{}cccccc@{}}
\toprule
$s$ & $k=1$ & $k=2$ & $k=3$ & $k=4$ & $k=5$\\
\midrule
1 & 3 & 7\\
2 & 5 & 8 & 13\\
3 & 7 & 10 & 14 & 19\\
4 & 10 & 13 & \textbf{16} (17) & \textbf{20} (22)\\
5 & 13 & 16 & \textbf{19} (20) & \textbf{24} (25) & \textbf{28} (31)\\
6 & -- & 19 & 23 & \textbf{27} (28) & \textbf{32} (34)\\
7 & -- & -- & \textbf{26} (27) & \textbf{31} (32) & \textbf{35} (38)\\
\bottomrule
\end{tabular}
\end{table}

The maps $J_{s,k}$ have few variables, and the moves of Proposition~\ref{prop:moves} hold for any system of symmetric bilinear forms in at least three variables, so we ran the
search of Section~\ref{sec:search} on them directly (Table~\ref{tab:rho}). For $s=k=3$ it finds nothing better than the old rule, unlike over $\mathbb{F}_3$,
where 13 products suffice~\cite{pullagurla2026}. At $(s,k)=(4,3)$, $(4,4)$ and $(5,5)$ it finds 16, 20 and 28 instead of 17, 22 and 31, and at $(5,3)$, used only for $n=20$, 19 instead of 20. Inserted into
Theorem~\ref{thm:boundary}, these give the entries of Table~\ref{tab:results} for $n\ge13$, with the pieces listed in Table~\ref{tab:config}.

The curves are
the elliptic curves $E_3: y^3=x^2+x$ and $E_2: y^3+y^2+xy+x^2+1=0$, with 3 and 2 rational points, and the curve $X_3: x^3+xy^2+xy+y^4+y+1=0$ of genus three with 3 rational points (affine equations of smooth plane models; $E_3$ has $3,3,2,0,6,11$ places of degree $1,\dots,6$, $E_2$ has $2,3,4,2,4,6$ and $X_3$ has $3,2,6,4,2,5$). The quadratic and cubic places use Karatsuba's formula and the quartic places use it twice; for the quintic and sextic places we used our search, which reaches the known values 13 and 15 at once.

\paragraph*{An example} For $n=14$ take $k=3$, $m=11$ and $J_{4,3}$, so $s=4$, on $E_3$. Besides $Q$ the curve has two rational points, three places of degree two and two of degree three. Order~3 at both rational points and every place of degree two and three once give $\deg G=3+3+3\cdot2+2\cdot3=18$, so $s+\deg G=22=2m+g-1$. For this $G$ the construction succeeds (checked as in Section~\ref{sec:verif}), giving
\begin{align*}
\rk(T_{14})&\le\rho(4,3)+2\mu(1,3)+3\mu(2,1)+2\mu(3,1)\\
&\le16+10+9+12=47.
\end{align*}
On $\mathbb{P}^1$ the degree condition is one lower, but there is only one place of degree two, and the next cheapest pieces, orders above three at the rational points and places of degree three or four, cost two or more products per unit of degree. Even with the maps of Table~\ref{tab:rho}, the least value of the bound on $\mathbb{P}^1$ is 48, as in rule~\eqref{eq:rule2}. With the old maps, curves of genus at most four also give 48 at best, so the saving needs both the curve and the new map.

\begin{table}[t]
\caption{The algorithms of Theorem~\ref{thm:boundary} in Table~\ref{tab:results}: curve, map at $Q$, orders at the other rational points, and number of places of degree 2, 3, 4 and 6, each with multiplicity one (none of degree five is used). In every row $s+\deg G=2m+g-1$.}
\label{tab:config}
\centering
\setlength{\tabcolsep}{3.4pt}
\begin{tabular}{@{}rcccccccc@{}}
\toprule
$n$ & curve & map & orders & 2 & 3 & 4 & 6 & rank\\
\midrule
13 & $E_3$ & $J_{3,3}$ & 3,2 & 3 & 2 &  &  & 43\\
14 & $E_3$ & $J_{4,3}$ & 3,3 & 3 & 2 &  &  & 47\\
15 & $E_3$ & $J_{4,4}$ & 3,3 & 3 & 2 &  &  & 51\\
16 & $E_2$ & $J_{4,3}$ & 3 & 3 & 3 & 1 &  & 57\\
17 & $E_2$ & $J_{4,3}$ & 2 & 3 & 4 & 1 &  & 61\\
18 & $E_2$ & $J_{4,4}$ & 2 & 3 & 4 & 1 &  & 65\\
19 & $E_2$ & $J_{3,3}$ & 3 & 3 & 4 & 2 &  & 70\\
20 & $E_2$ & $J_{5,3}$ & 3 & 3 & 4 & 2 &  & 75\\
21 & $E_2$ & $J_{4,4}$ & 2 & 3 & 4 & 1 & 1 & 80\\
22 & $E_2$ & $J_{5,5}$ & 3 & 3 & 4 & 2 &  & 84\\
23 & $E_2$ & $J_{4,4}$ & 2 & 3 & 4 & 2 & 1 & 89\\
24 & $E_2$ & $J_{4,4}$ & 4 & 3 & 4 & 2 & 1 & 94\\
25 & $E_2$ & $J_{5,5}$ & 3 & 3 & 4 & 2 & 1 & 99\\
26 & $E_2$ & $J_{4,4}$ & 2 & 3 & 4 & 2 & 2 & 104\\
27 & $X_3$ & $J_{4,4}$ & 3,3 & 2 & 6 & 4 &  & 108\\
28 & $E_2$ & $J_{5,5}$ & 3 & 3 & 4 & 2 & 2 & 114\\
29 & $E_2$ & $J_{4,4}$ & 2 & 3 & 4 & 2 & 3 & 119\\
30 & $X_3$ & $J_{4,4}$ & 3,3 & 2 & 6 & 4 & 1 & 123\\
\bottomrule
\end{tabular}
\end{table}

For $n=13$, $16$, $17$, $19$ and $20$ we found nothing below column ``curves''. For $n=16$, $20$ and $21$ the least value of the bound of Theorem~\ref{thm:boundary} that meets the degree condition, over all curves of genus at most four and with the values of Table~\ref{tab:rho}, is one lower (56, 74 and 79).
Each is reached by one configuration only, on the elliptic curve $E_2$: $J_{4,4}$, order 2, 2 and 4 at the second rational point, all three places of degree two, all four of degree three and, for $n=20$ and $21$, both of degree four. So $G$ is fixed, $s+\deg G=2m$, and the configuration fails the conditions. Our builder confirms this: 19, 26 and 22 attempts with different divisors $D$ all failed, while for the configuration of Table~\ref{tab:config} with $n=21$, which leaves a choice of places, 4 of 10 attempts with random choices succeeded. The reason is the following. Take $Q$ as the origin of the group law and let $R$ be the other rational point. As $E_2(\F)$ has order two, $R$ has order two. An elliptic curve in characteristic~2 has at most one point of order two, so $R$ is the only one in each group $E_2(\mathbb{F}_{2^d})$, and the points of that group sum to $R$, as in any finite abelian group with a single element of order two. By induction on $d$, the points of exact degree $d\ge2$ sum to zero, so the sum of all places of degree $d$ is linearly equivalent to a multiple of $Q$. The group of divisor classes of degree zero of $E_2$ has order two, and on an elliptic curve a divisor of degree zero is non-special exactly when it is not principal, so non-speciality of $D-mQ$ forces $D\sim mQ+R-Q$ and hence $2D\sim2mQ$. Here $G$ contains every place of each degree $d\ge2$ that it uses, the order $u$ at $R$ is even and $s+\deg G=2m$, so $2D-sQ-G\sim u(Q-R)\sim0$ and $\ell(2D-sQ-G)=1$. In particular every $D$ fails, which is what the builder found.

\section{Verification}\label{sec:verif}

\paragraph*{Exact checks} Each algorithm passes two separately written programs: the check inside the search or construction program, and a standalone checker that builds the target from
definition~\eqref{eq:trunc} and compares all $n^3$ coefficients. That comparison is a complete proof over $\F$. For $n\le13$ a third program evaluated the algorithm on all $2^{2n}$ input pairs, up to $6.7\times10^7$.

\paragraph*{Lean certificates} For a statement that does not depend on our own code, we generate a Lean~4 certificate for each algorithm. The theorem statement lives in a fixed file pinned by its SHA-256 hash and defines the truncated
product from $i+j=k$, not from the algorithm. These definitions are the whole of what a reader must trust:
\begin{lstlisting}
def coef (L : List (List Nat)) (x y : Nat) : Nat :=
  (L.getD x []).getD y 0
def truncSpec {α : Type} [Ring α] {n : Nat}
    (a b : Fin n → α) (k : Fin n) : α :=
  ∑ i : Fin n, ∑ j : Fin n,
    if i.val + j.val = k.val then a i * b j else 0
def algEval {α : Type} [Ring α] {n : Nat} (R : Nat)
    (U V W : List (List Nat)) (a b : Fin n → α) (k : Fin n) : α :=
  ∑ t : Fin R, (coef W t.val k.val) •
    ((∑ i : Fin n, (coef U t.val i.val) • a i) *
     (∑ j : Fin n, (coef V t.val j.val) • b j))
def CertStatement (n R : Nat) (U V W : List (List Nat)) : Prop :=
  ∀ {α : Type} [Ring α] [CharP α 2] (a b : Fin n → α) (k : Fin n),
    truncSpec a b k = algEval R U V W a b k
\end{lstlisting}
Thus \texttt{truncSpec} is $\sum_{i+j=k}a_ib_j$, and \texttt{algEval} evaluates \eqref{eq:bilinear} with the $R$ products given by the 0/1 lists \texttt{U}, \texttt{V} and \texttt{W}, an absent entry counting as~0. Rings have an identity but need not be commutative, and every product keeps $a$ on the left and $b$ on the right.
A generic theorem, proved once, states that the identity holds in every ring of characteristic~2 provided that
\begin{equation}
\Big(\sum_{t}\gamma_{t,k}\,\alpha_{t,i}\,\beta_{t,j}\Big)\bmod 2=[\,i+j=k\,]\quad\text{for all }i,j,k<n, \label{eq:brent}
\end{equation}
with the sum taken in the natural numbers. Its proof expands each product, exchanges the sums and uses $2=0$; it never uses $a_ib_j=b_ja_i$. Each certificate then consists of the data and three lines, for example
\begin{lstlisting}
theorem cert_main : CertStatement 12 38 certU certV certW := by
  intro α _ _ a b k
  exact main_gen 12 38 certU certV certW (by decide +kernel) a b k
\end{lstlisting}
The Lean kernel evaluates the $n^3$ cases of~\eqref{eq:brent} itself. No compiled code is trusted, and the only axioms used are \texttt{propext}, \texttt{Classical.choice} and \texttt{Quot.sound}. The program that writes the data does not check
the algorithm, so a wrong one gives a certificate that fails to build. A build takes 8~s for $n=9$, 12~s for $n=12$ and 273~s for $n=30$ on one core, with other jobs running on the machine.

\paragraph*{Further checks} For $n\le13$ a fourth program, which shares no code with the others, writes each algorithm and the definition~\eqref{eq:trunc} as two circuits and proves them equal for all inputs with the SAT-based equivalence check of Yosys. It passes for the five algorithms with $9\le n\le13$; for $n=13$ the proof took 48 minutes on four cores.

\paragraph*{Every check fails on a broken input} A check that has never rejected anything proves little. In each of the 22 algorithms for $9\le n\le30$ we changed one randomly chosen coefficient $\alpha_{t,i}$, $\beta_{t,j}$ or $\gamma_{t,k}$ of one product, three times over, and the standalone checker rejected all 66 copies. For $n\le13$ the exhaustive test of such a copy found exactly a quarter of all input pairs wrong, for example 4{,}194{,}304 of 16{,}777{,}216 for $n=12$, as it must: the error is a single product of two linear forms, which is nonzero on a quarter of the pairs. Certificates generated from broken copies, one for $n=12$ and one for the curve algorithm with $n=14$, fail to build, the kernel reporting the identity false.
 The SAT check returned a counterexample for each such copy with $n\le13$.

\paragraph*{Characteristic 2 is needed} The coefficients of~\eqref{eq:bilinear} cancel only modulo~2. Read over $\mathbb{Z}$ with the same 0/1 coefficients, the algorithms of Section~\ref{sec:alg} are wrong in 159, 214, 388 and 590 of
the $n^3$ coefficients for $n=9,\dots,12$. We claim nothing outside characteristic~2.

\section{The algorithms}\label{sec:alg}
Tables~\ref{tab:alg} and~\ref{tab:alg12} list the four searched algorithms and Table~\ref{tab:J} the boundary maps $J_{4,4}$ and $J_{5,5}$. All are symmetric, so one index set gives $\alpha_t=\beta_t$ and a second gives $\gamma_t$. Digit $d$ stands for $a_d$, $b_d$ or $c_d$, and \texttt{A}, \texttt{B} for 10 and 11.
For $n=12$, $P_{13}=(a_{1}+a_{2}+a_{10})(b_{1}+b_{2}+b_{10})$ is added to $c_{10}$ and $c_{11}$. In Table~\ref{tab:J}, digits on the left are coefficients of $A_0$ and letters \texttt{a}--\texttt{e} the coefficients $0$--$4$ of $A_1$; on the right, digits are the
coefficients of $A_0B_0$ and letters those of the cross term. The tables were rendered from the checked files. Of the algorithms our runs produced at each rank, each searched algorithm listed is the one with the fewest XORs (see Section~\ref{sec:disc}) after the substitutions $a\mapsto u\,a(\varphi(x))$, $b\mapsto u\,b(\varphi(x))$ with $u$ a unit and $\varphi(x)=x+\dots$, which map algorithms for $T_n$ to algorithms for $T_n$; the substituted algorithms were checked again.

\paragraph*{Reading the tables} For $n=9$ the only product with 0 in $\gamma_t$ is $P_1=a_0b_0$, so $c_0=P_1$. Digit 1 appears in $\gamma_t$ for $t=12$, $14$, $17$ and $21$. With $u=a_4+a_7$ and $v=b_4+b_7$ these products are $uv$, $(a_0+u)(b_0+v)$, $(a_1+u)(b_1+v)$ and $(a_0+a_1+u)(b_0+b_1+v)$. Over $\F$ the four copies of $uv$ and the terms linear in $u$ or $v$ cancel in their sum, leaving
$a_0b_0+a_1b_1+(a_0+a_1)(b_0+b_1)=a_0b_1+a_1b_0=c_1$.

\begin{table*}[t]
\caption{Algorithms for $n=9$, $10$ and $11$ with 25, 30 and 34 products. $P_t=(\sum_{i\in\alpha_t}a_i)(\sum_{i\in\alpha_t}b_i)$ is added to every $c_k$ with $k\in\gamma_t$.}
\label{tab:alg}
\centering\footnotesize
\begin{minipage}[t]{0.31\textwidth}\centering $n=9$\\[3pt]
\begin{tabular}{@{}r@{~~}l@{~~}l@{\hspace{1.1em}}r@{~~}l@{~~}l@{}}
\toprule
$t$ & $\alpha_t{=}\beta_t$ & $\gamma_t$ & $t$ & $\alpha_t{=}\beta_t$ & $\gamma_t$ \\
\midrule
1 & \texttt{0} & \texttt{02348} & 14 & \texttt{047} & \texttt{17} \\
2 & \texttt{3} & \texttt{3468} & 15 & \texttt{124} & \texttt{45678} \\
3 & \texttt{5} & \texttt{568} & 16 & \texttt{146} & \texttt{2368} \\
4 & \texttt{8} & \texttt{8} & 17 & \texttt{147} & \texttt{18} \\
5 & \texttt{02} & \texttt{2457} & 18 & \texttt{156} & \texttt{6} \\
6 & \texttt{03} & \texttt{347} & 19 & \texttt{235} & \texttt{57} \\
7 & \texttt{08} & \texttt{8} & 20 & \texttt{246} & \texttt{2367} \\
8 & \texttt{12} & \texttt{256} & 21 & \texttt{0147} & \texttt{1} \\
9 & \texttt{24} & \texttt{456} & 22 & \texttt{0234} & \texttt{47} \\
10 & \texttt{35} & \texttt{578} & 23 & \texttt{0256} & \texttt{6} \\
11 & \texttt{46} & \texttt{23} & 24 & \texttt{1234} & \texttt{4} \\
12 & \texttt{47} & \texttt{178} & 25 & \texttt{1246} & \texttt{2378} \\
13 & \texttt{025} & \texttt{56} &  & &  \\
\bottomrule
\end{tabular}
\end{minipage}\hfill
\begin{minipage}[t]{0.32\textwidth}\centering $n=10$\\[3pt]
\begin{tabular}{@{}r@{~~}l@{~~}l@{\hspace{1.1em}}r@{~~}l@{~~}l@{}}
\toprule
$t$ & $\alpha_t{=}\beta_t$ & $\gamma_t$ & $t$ & $\alpha_t{=}\beta_t$ & $\gamma_t$ \\
\midrule
1 & \texttt{0} & \texttt{069} & 16 & \texttt{36} & \texttt{349} \\
2 & \texttt{4} & \texttt{4} & 17 & \texttt{45} & \texttt{578} \\
3 & \texttt{8} & \texttt{8} & 18 & \texttt{89} & \texttt{9} \\
4 & \texttt{02} & \texttt{245} & 19 & \texttt{012} & \texttt{25789} \\
5 & \texttt{06} & \texttt{235689} & 20 & \texttt{026} & \texttt{1789} \\
6 & \texttt{08} & \texttt{89} & 21 & \texttt{027} & \texttt{789} \\
7 & \texttt{14} & \texttt{46} & 22 & \texttt{036} & \texttt{34} \\
8 & \texttt{16} & \texttt{2356} & 23 & \texttt{089} & \texttt{9} \\
9 & \texttt{17} & \texttt{9} & 24 & \texttt{126} & \texttt{1346} \\
10 & \texttt{18} & \texttt{9} & 25 & \texttt{345} & \texttt{56789} \\
11 & \texttt{25} & \texttt{67} & 26 & \texttt{0126} & \texttt{12457} \\
12 & \texttt{26} & \texttt{123569} & 27 & \texttt{0127} & \texttt{89} \\
13 & \texttt{27} & \texttt{79} & 28 & \texttt{0134} & \texttt{45} \\
14 & \texttt{34} & \texttt{45689} & 29 & \texttt{1245} & \texttt{56} \\
15 & \texttt{35} & \texttt{679} & 30 & \texttt{012345} & \texttt{5} \\
\bottomrule
\end{tabular}
\end{minipage}\hfill
\begin{minipage}[t]{0.34\textwidth}\centering $n=11$\\[3pt]
\begin{tabular}{@{}r@{~~}l@{~~}l@{\hspace{1.1em}}r@{~~}l@{~~}l@{}}
\toprule
$t$ & $\alpha_t{=}\beta_t$ & $\gamma_t$ & $t$ & $\alpha_t{=}\beta_t$ & $\gamma_t$ \\
\midrule
1 & \texttt{0} & \texttt{0579} & 18 & \texttt{012} & \texttt{25689} \\
2 & \texttt{4} & \texttt{46789A} & 19 & \texttt{028} & \texttt{8} \\
3 & \texttt{8} & \texttt{A} & 20 & \texttt{037} & \texttt{13467} \\
4 & \texttt{A} & \texttt{A} & 21 & \texttt{127} & \texttt{34578} \\
5 & \texttt{04} & \texttt{456} & 22 & \texttt{128} & \texttt{9} \\
6 & \texttt{07} & \texttt{3568A} & 23 & \texttt{137} & \texttt{1567} \\
7 & \texttt{0A} & \texttt{A} & 24 & \texttt{279} & \texttt{9A} \\
8 & \texttt{15} & \texttt{567} & 25 & \texttt{0137} & \texttt{14589A} \\
9 & \texttt{17} & \texttt{35689} & 26 & \texttt{0156} & \texttt{245789} \\
10 & \texttt{26} & \texttt{678} & 27 & \texttt{0245} & \texttt{2456A} \\
11 & \texttt{27} & \texttt{345789} & 28 & \texttt{0246} & \texttt{24A} \\
12 & \texttt{28} & \texttt{89A} & 29 & \texttt{0279} & \texttt{9} \\
13 & \texttt{35} & \texttt{69A} & 30 & \texttt{1256} & \texttt{24567A} \\
14 & \texttt{36} & \texttt{568A} & 31 & \texttt{1279} & \texttt{A} \\
15 & \texttt{37} & \texttt{1389} & 32 & \texttt{3456} & \texttt{57} \\
16 & \texttt{45} & \texttt{24679A} & 33 & \texttt{01356} & \texttt{56789A} \\
17 & \texttt{46} & \texttt{247} & 34 & \texttt{12346} & \texttt{5} \\
\bottomrule
\end{tabular}
\end{minipage}
\end{table*}
\begin{table*}[t]
\begin{minipage}[t]{0.38\textwidth}
\caption{The algorithm for $n=12$ with 38 products, in the notation of Table~\ref{tab:alg}.}
\label{tab:alg12}
\centering\footnotesize
\begin{tabular}{@{}r@{~~}l@{~~}l@{\hspace{1.1em}}r@{~~}l@{~~}l@{}}
\toprule
$t$ & $\alpha_t{=}\beta_t$ & $\gamma_t$ & $t$ & $\alpha_t{=}\beta_t$ & $\gamma_t$ \\
\midrule
1 & \texttt{0} & \texttt{019B} & 20 & \texttt{39A} & \texttt{A} \\
2 & \texttt{1} & \texttt{124578AB} & 21 & \texttt{0249} & \texttt{23469AB} \\
3 & \texttt{5} & \texttt{458} & 22 & \texttt{1236} & \texttt{489A} \\
4 & \texttt{7} & \texttt{56AB} & 23 & \texttt{1248} & \texttt{3679AB} \\
5 & \texttt{01} & \texttt{1578} & 24 & \texttt{2345} & \texttt{56AB} \\
6 & \texttt{2A} & \texttt{AB} & 25 & \texttt{2346} & \texttt{4AB} \\
7 & \texttt{36} & \texttt{689} & 26 & \texttt{2348} & \texttt{3678} \\
8 & \texttt{49} & \texttt{2346B} & 27 & \texttt{379B} & \texttt{B} \\
9 & \texttt{035} & \texttt{5} & 28 & \texttt{01347} & \texttt{4569} \\
10 & \texttt{047} & \texttt{4579B} & 29 & \texttt{0139A} & \texttt{A} \\
11 & \texttt{048} & \texttt{367B} & 30 & \texttt{01467} & \texttt{46789A} \\
12 & \texttt{049} & \texttt{2346} & 31 & \texttt{02348} & \texttt{3678B} \\
13 & \texttt{12A} & \texttt{AB} & 32 & \texttt{02367} & \texttt{4789A} \\
14 & \texttt{137} & \texttt{567A} & 33 & \texttt{0379B} & \texttt{B} \\
15 & \texttt{148} & \texttt{367AB} & 34 & \texttt{13567} & \texttt{6789A} \\
16 & \texttt{245} & \texttt{458} & 35 & \texttt{23456} & \texttt{6B} \\
17 & \texttt{248} & \texttt{3679} & 36 & \texttt{23457} & \texttt{47} \\
18 & \texttt{249} & \texttt{23469A} & 37 & \texttt{124567} & \texttt{4678A} \\
19 & \texttt{257} & \texttt{467} & 38 & \texttt{134567} & \texttt{469} \\
\bottomrule
\end{tabular}
\end{minipage}\hfill
\begin{minipage}[t]{0.60\textwidth}
\caption{The boundary maps $J_{4,4}$ with 20 products (left) and $J_{5,5}$ with 28 products (right).}
\label{tab:J}
\centering\footnotesize
\begin{minipage}[t]{0.46\textwidth}\centering
\begin{tabular}{@{}r@{~}l@{~}l@{\hspace{0.6em}}r@{~}l@{~}l@{}}
\toprule
$t$ & $\alpha_t{=}\beta_t$ & $\gamma_t$ & $t$ & $\alpha_t{=}\beta_t$ & $\gamma_t$ \\
\midrule
1 & \texttt{0} & \texttt{023b} & 11 & \texttt{abd} & \texttt{d} \\
2 & \texttt{b} & \texttt{3bc} & 12 & \texttt{012b} & \texttt{23} \\
3 & \texttt{c} & \texttt{1c} & 13 & \texttt{01ab} & \texttt{2b} \\
4 & \texttt{0c} & \texttt{1cd} & 14 & \texttt{01ac} & \texttt{13d} \\
5 & \texttt{01b} & \texttt{3bd} & 15 & \texttt{0abd} & \texttt{d} \\
6 & \texttt{02a} & \texttt{2c} & 16 & \texttt{12ab} & \texttt{cd} \\
7 & \texttt{02b} & \texttt{23c} & 17 & \texttt{13bc} & \texttt{12ad} \\
8 & \texttt{0ab} & \texttt{2bc} & 18 & \texttt{013bc} & \texttt{12a} \\
9 & \texttt{12a} & \texttt{2cd} & 19 & \texttt{13abc} & \texttt{123ad} \\
10 & \texttt{1ac} & \texttt{13} & 20 & \texttt{013abc} & \texttt{123a} \\
\bottomrule
\end{tabular}
\end{minipage}\hfill\begin{minipage}[t]{0.5\textwidth}\centering
\begin{tabular}{@{}r@{~}l@{~}l@{\hspace{0.6em}}r@{~}l@{~}l@{}}
\toprule
$t$ & $\alpha_t{=}\beta_t$ & $\gamma_t$ & $t$ & $\alpha_t{=}\beta_t$ & $\gamma_t$ \\
\midrule
1 & \texttt{0} & \texttt{0abe} & 15 & \texttt{0abc} & \texttt{cd} \\
2 & \texttt{4} & \texttt{4d} & 16 & \texttt{123a} & \texttt{ae} \\
3 & \texttt{02} & \texttt{24cde} & 17 & \texttt{123b} & \texttt{3ae} \\
4 & \texttt{04} & \texttt{4de} & 18 & \texttt{23ab} & \texttt{34ad} \\
5 & \texttt{ab} & \texttt{34abd} & 19 & \texttt{34bd} & \texttt{14bc} \\
6 & \texttt{012} & \texttt{2c} & 20 & \texttt{0123a} & \texttt{a} \\
7 & \texttt{02b} & \texttt{3abc} & 21 & \texttt{012bc} & \texttt{24abde} \\
8 & \texttt{0bc} & \texttt{24abcd} & 22 & \texttt{02abc} & \texttt{cd} \\
9 & \texttt{12b} & \texttt{3abcd} & 23 & \texttt{034bd} & \texttt{14bce} \\
10 & \texttt{1ab} & \texttt{34abe} & 24 & \texttt{123ab} & \texttt{34ae} \\
11 & \texttt{1bc} & \texttt{24abe} & 25 & \texttt{134bd} & \texttt{14bcde} \\
12 & \texttt{2bc} & \texttt{24abc} & 26 & \texttt{0134bd} & \texttt{14bcd} \\
13 & \texttt{014a} & \texttt{e} & 27 & \texttt{24abcde} & \texttt{e} \\
14 & \texttt{023b} & \texttt{3ade} & 28 & \texttt{024abcde} & \texttt{e} \\
\bottomrule
\end{tabular}
\end{minipage}
\end{minipage}
\end{table*}

\section{Discussion}\label{sec:disc}

\paragraph*{How far from optimal} The lower bounds are 21 (22 in~\cite{scientist42}), 24 and 27 for $n=9,10,11$~\cite{wang2026lower}. They give $\rk(T_{12})\ge29$ by the substitution method~\cite{burgisser1997act}: some product contains $a_{11}$, and it vanishes when
$a_{11}$ is replaced by a suitable linear form in the other $a_i$. A remaining product contains $b_{11}$, because $c_{11}$ still contains $a_0b_{11}$, and can be removed the same way. Neither step changes $c_0,\dots,c_{10}$, so an algorithm for $T_{11}$ with two fewer products remains. The
gaps are wide. Longer runs aimed below our values, each of about $8\cdot10^{10}$ moves, found nothing: three for $n=11$, four for $n=12$, nine for $n=13$ and eight for $n=14$, the last from known algorithms with 48 or 49 products. Most of those for $n=12$ and $13$ did not even reach our own values, so this says little about optimality.

\paragraph*{What the additions cost} We minimised products only. A linear form with $w$ terms costs $w-1$ XORs. Without sharing subexpressions, the algorithms of Section~\ref{sec:alg} need 135, 167, 228 and 321 XORs for
$n=9,10,11,12$, against 36, 45, 55 and 66 for the schoolbook method. In a plain gate count they are therefore the more expensive circuits. They matter where multiplications dominate: as bilinear upper bounds, as base cases of recursive or
tensored constructions in which each product is itself a large multiplication, and where a nonlinear gate costs much more than a linear one, as in masked implementations~\cite{ishai2003private} and garbled circuits with free XOR
gates~\cite{kolesnikov2008freexor}. The certificates hold in every ring of characteristic~2, so the coefficients may themselves be polynomials or matrices over $\F$. We have not evaluated any of these settings.

\paragraph*{Truncated against full products} For $n=9,\dots,15$ our bounds are 83 to 90\% of those for the full product $P_n$ in Section~\ref{sec:base}, against 53 to 56\% for the schoolbook method.

\paragraph*{Limitations}
\begin{itemize}
\item The results hold in characteristic~2 only, and all are upper bounds.
\item The baseline is the best we could derive from the methods we know, and we found its curve part only while revising this paper. It covers curves of genus at most six, not higher. A construction that we do not know could already give some of our values.
\item Our literature search, last repeated on 11~December 2026, found no bound at or below ours for $n=12$ or for the sizes $n\ge14$ where we claim an improvement. We know some older sources only from abstracts or later papers.
\item The search is heuristic, and the numbers of runs in Tables~\ref{tab:temp} and~\ref{tab:runs} are small.
\item The bounds on $\rho(s,k)$ in Table~\ref{tab:rho} come from the same search; we prove no lower bounds on $\rho(s,k)$.
\end{itemize}

\section{Conclusion}
Symmetric search and small boundary maps inserted into interpolation on curves lower the number of multiplications for truncated binary products below
what the published methods we know give on curves of genus at most six, for $n=12$, $14$, $15$, $18$ and every $n$ from $21$ to $30$, and reach the values posted in December 2026 for $n=9$ to $11$, with a Lean proof for each algorithm. The main open points are an
algebraic explanation of the 38 for $n=12$, better bounds on $\rho(s,k)$, which would improve most entries for $n\ge13$, and fewer additions at the same rank.
As the bound of Theorem~\ref{thm:boundary} is a sum, one product less for $J_{4,4}$ would lower at least the nine entries of Table~\ref{tab:results} that use it ($n=15$, $18$, $21$, $23$, $24$, $26$, $27$, $29$ and $30$) by one, and one less for $J_{5,5}$ the entries for $n=22$, $25$ and $28$. Another open point is whether 56, 74 and 79 can be reached for $n=16$, $20$ and $21$: with the maps of Table~\ref{tab:rho}, the only configurations on curves of genus at most four that give them fail (Section~\ref{sec:boundary}).

\section*{Data availability}
The algorithms for $n=12$ and $n=13$ are public in~\cite[comment of 10~Dec.\ 2026]{slime2026}. The full artifact is available to the reviewers through the editorial office and will be released with the paper. It contains all algorithms for
$9\le n\le30$ and the baseline algorithms, the maps $J_{s,k}$, the standalone checker, the search and construction programs, the logs and seeds of Tables~\ref{tab:temp} and~\ref{tab:runs}, the Lean statement, proof, generator and certificates with the compiler output (Lean~4.36.0, Mathlib
commit \texttt{fc4f59e5}), and a list of SHA-256 hashes with OpenTimestamps proofs. For example, \texttt{redsa2 12 1 13 240 0.12 0.12 3e8 12 38} (size, $K$, seed, seconds, start and end temperature, cooling period, window, target) rebuilds our posted algorithm for $n=12$, byte for byte, in about two minutes on one core.
A script that needs only the Python standard library reruns the standalone checker on every algorithm, checks that the two file formats agree, and checks the maps $J_{s,k}$, the place formulas, the recorded Lean outputs and every SHA-256 hash; it exits with an error if any check fails. The Lean builds, the exhaustive evaluation and the SAT check are run separately.

\section*{Acknowledgment}
Claude models (Anthropic), used through Claude Code~\cite{claudecode}, assisted under the author's direction
with the literature search, with devising and writing the search, construction, checking and verification software, with running the searches, and with
drafting and editing the text of all sections. Every reported algorithm was verified by the
checks described in Section~\ref{sec:verif}. The author takes full responsibility for the
content.

\bibliographystyle{IEEEtran}
\bibliography{refs_tc10}

\end{document}